\documentclass[letterpaper,twocolumn,10pt]{article}
\usepackage{usenix2019_v3}

\usepackage{graphicx}
\usepackage{amsmath}
\usepackage{amssymb}
\usepackage{xspace}
\usepackage{array}
\usepackage{booktabs}

\newcolumntype{L}[1]{>{\raggedright\arraybackslash}p{#1}}
\newcolumntype{R}[1]{>{\raggedleft\arraybackslash}p{#1}}

\begin{document}

\date{}

\newcommand{\NAME}{coManager\xspace}

\title{\NAME{}: Coordinating Heterogeneous Workloads through SLO-Driven GPU API Gating}

\author{
{\rm Zhongchun Zheng}\\
\text{zhengzhch3@mail2.sysu.edu.cn}\\
Sun Yat-sen University \\
\and
{\rm Yuhao Gu}\\
\text{guyh9@mail2.sysu.edu.cn}\\
Sun Yat-sen University
\and
{\rm Yi Xiao}\\
\text{xiaoy398@mail2.sysu.edu.cn}\\
Sun Yat-sen University
\and
{\rm Nong Xiao}\\
\text{xiaon6@mail.sysu.edu.cn}\\
Sun Yat-sen University
\and
{\rm Xianwei Zhang}\\
\text{zhangxw79@mail.sysu.edu.cn}\\
Sun Yat-sen University
}

\maketitle
\begin{abstract}

GPUs deployed in edge servers and workstations are increasingly required to concurrently execute heterogeneous workloads, including AI inference, graphics rendering, and image generation.
However, existing applications and software stacks are typically designed under the assumption of exclusive access to hardware resources, lacking awareness of or coordination with other concurrent workloads.
Consequently, they often suffer from severe resource contention and performance interference in mixed-workload scenarios.
Meanwhile, from the user's perspective, these workloads tend to differ in their service-level objectives (SLOs) and desired priorities, creating substantial opportunities for user-centric, differentiated GPU resource scheduling.

To exploit this opportunity and improve user experience, we present \NAME{}, a GPU resource manager that coordinates heterogeneous GPU workloads through SLO-driven scheduling enforced by user-space GPU API gating.
\NAME{} uses application-level SLO feedback to coordinate GPU submissions across concurrent workloads, without merging them into a single runtime or modifying GPU drivers. It preserves concurrent sharing whenever foreground latency headroom permits, temporarily restricts competing submissions when that headroom falls below a safety margin, and adapts sharing as contention changes while exploiting idle periods for background work.
We evaluate \NAME{} on an NVIDIA A100 GPU with eight representative workloads spanning AI inference, graphics rendering, and image generation across CUDA and Vulkan.
The results show that \NAME{} achieves $100\%$ foreground SLO attainment in the dynamic and headroom experiments while delivering $1.72\times$ higher background throughput than static priority.

\end{abstract}

\section{Introduction}

With the growing deployment of AI applications in edge servers and workstations, GPUs are increasingly required to execute diverse AI and graphics workloads concurrently, resulting in a complex mixed-workload environment.
Nowadays, a typical workstation may assist a developer with code completion, transcribe a meeting, generate images in the background, and render a desktop interface or 3D scene in real time---all on the same GPU. These workloads have different performance goals: interactive token generation and frame-paced GUIs require predictable tail latency, whereas background workloads need sustained throughput without starvation.

However, existing applications and software stacks are typically designed under the assumption of exclusive GPU access. In the above scenario, the code assistant may rely on vLLM~\cite{ref-vllm}, the meeting transcriber on ONNX Runtime~\cite{onnxruntime} with Whisper~\cite{ref-whisper}, the image generator on Diffusers~\cite{von-platen-etal-2022-diffusers} with SDXL~\cite{ICLR2024_081b0806}, and the desktop renderer on a separate Vulkan-based engine~\cite{ref-vulkan}. None of these software stacks was designed with the others in mind; each schedules and submits work independently, without knowing what else is running on the GPU. When colocated, they contend for GPU resources without coordinating with one another. A burst of background computation, for example, can delay the code assistant's next response or make an otherwise smooth desktop stutter. Managing such interference is challenging because workloads differ in their service-level objectives (SLOs) and priorities, which cannot be inferred from GPU activity alone.

Existing mechanisms address only part of this problem.
Application-internal schedulers~\cite{ref-clockwork,ref-orca,ref-vllm,ref-sarathi,ref-distserve,ref-llumnix} observe request queues, prompt lengths, and latency progress, but cannot directly regulate GPU submissions from other processes.
Consolidating workloads into a single runtime can be effective and practical for domain-specific, vertically integrated software stacks~\cite{ref-salus,ref-clockwork}. However, such an approach is impractical for general-purpose edge servers and workstations, where applications are developed independently and may have little in common beyond their shared use of the GPU.
Lower-level GPU-sharing mechanisms can regulate submissions from multiple processes, but often lack comprehensive API coverage, request-level SLO visibility, or both. Existing CUDA-level sharing mechanisms~\cite{ref-mps,ref-tgs,ref-orion,ref-usher,ref-xsched} cannot control Vulkan submissions, leaving graphics workloads unmanaged, so throttling CUDA jobs can merely shift contention to Vulkan rendering. Meanwhile, utilization-driven time-slicing~\cite{ref-krypton} cannot distinguish harmless concurrent sharing from an impending SLO violation.

We present \NAME{}, a GPU resource manager  that coordinates heterogeneous workloads through SLO-driven scheduling enforced by user-space GPU API gating. Applications and users can configure SLO policies dynamically through \NAME{}'s interface, and lightweight adapters report runtime feedback, including request progress and observed latency. \NAME{} translates these signals into GPU submission permissions maintained in shared memory. An \texttt{LD\_PRELOAD} shim intercepts CUDA and Vulkan API calls and enforces these permissions at the submission boundary. This design bridges application-level SLOs and low-level GPU control without merging workloads into a single runtime or modifying GPU drivers.

However, when \NAME{} blocks competing submissions to protect foreground SLOs, foreground latency no longer reflects ongoing contention and cannot indicate whether concurrent sharing can resume. \NAME{} therefore updates its contention estimate only from measurements collected during concurrent sharing and uses probes with runtime-specific timing. It also uses inter-request idle periods to run waiting background processes, pausing them when foreground work returns and resuming them during subsequent idle periods. Priority-bounded per-frame micro-slices allow GUIs to render alongside active foreground requests without exceeding their per-frame budgets.

Here we summarize our contributions as below:
\begin{itemize}

  \item We characterize GPU resource contention among colocated heterogeneous workloads and show that existing GPU-sharing mechanisms face two key limitations: incomplete or uncoordinated control over GPU command submissions, and limited visibility into application-level SLOs. Building on these findings, we propose a unified approach that uses live SLO feedback to coordinate GPU submissions across independent applications.

  \item We design and implement \NAME{}, which realizes this approach through user-space API gating, runtime-specific probing to safely resume sharing after exclusive periods, resumable starvation-relief credits to prevent background starvation, and priority-bounded per-frame budgets for graphics.

  \item We evaluate \NAME{} with eight representative workloads spanning AI inference, graphics rendering, and image generation on an NVIDIA A100 GPU, and demonstrate $100\%$ foreground SLO attainment in the dynamic and headroom experiments, $1.72\times$ higher background throughput than static priority, and a $28\times$ reduction in GUI p99 frame time over exclusive submission without per-frame budgets in the tested GUI-first configuration.

\end{itemize}

\begin{figure}[ht]
\centering\includegraphics[width=\columnwidth]{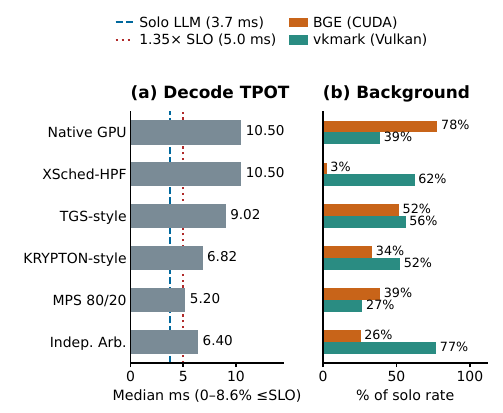}
\caption{GPU interference among colocated AI and graphics workloads under different sharing mechanisms on an NVIDIA A100 colocating llama.cpp, ONNX BGE (CUDA), and vkmark (Vulkan), with $\tau_{\mathrm{SLO}} = 5.0$\,ms
($1.35\times T_{\mathrm{solo}}$). TGS-style and KRYPTON-style are local policy reimplementations on our shim, not the original systems. (a) Median TPOT and SLO attainment. (b) Background throughput normalized to solo execution.}
\label{fig:motivation}\end{figure}

\section{Background and Motivation}\label{sec:motivation}

\begin{table*}[t]
\centering\footnotesize
\setlength{\tabcolsep}{3.5pt}
\renewcommand{\arraystretch}{1.08}
\caption{Comparison across request visibility and cross-process GPU control.}\label{tab:taxonomy}
\begin{tabular}{@{}L{1.66in}L{0.94in}L{0.88in}L{1.04in}L{0.86in}L{1.08in}@{}}
\hline
\textbf{System / Category} & \textbf{Control Scope} & \textbf{Signal} & \textbf{Sharing Mechanism} & \textbf{Memory Pressure} & \textbf{Enforcement Layer} \\
\hline
vLLM~\cite{ref-vllm}, Sarathi~\cite{ref-sarathi}, DistServe~\cite{ref-distserve}
  & Intra-process & Request TTFT/TPOT & Intra-framework batch & Paged KV cache & Framework scheduler \\
MIG~\cite{ref-mig}, MPS~\cite{ref-mps}, Green Ctx
  & CUDA only & None (static) & MIG/Green partition; MPS cap & Hard cap / OOM & HW / CUDA driver \\
TGS~\cite{ref-tgs}, Orion~\cite{ref-orion}, USHER~\cite{ref-usher}
  & CUDA only & Launch rate & Rate limit / queue & UVM paging & User-space CUDA shim \\
XSched~\cite{ref-xsched}
  & Multi-XPU & Prio / util.\ cap & Preemptible XQueue & Unmanaged & XQueue + driver TSG \\
KRYPTON~\cite{ref-krypton}
  & CUDA + Vulkan & NVML util.\ quota & MIG + time-slice & Driver quota / OOM & LKM \texttt{ioctl}+\texttt{SIGSEGV} \\
\textbf{\NAME{} (Ours)}
  & \textbf{CUDA + Vulkan} & \textbf{Live SLO headroom} & \textbf{Open share + gate} & \textbf{Coop.\ offload} & \textbf{User-space shim} \\
\hline
\end{tabular}

\end{table*}

\subsection{Split Between Request Visibility and GPU Control}
GPU resource management spans two layers that operate at different granularities. Applications organize computation around semantic units, such as inference requests, decoding iterations, and rendering frames, whereas GPU runtimes and drivers manage execution through kernels, command buffers, and hardware queues. Despite their heterogeneous execution semantics and submission APIs, these workloads contend for the same physical resources, including SMs, caches, and memory bandwidth. This mismatch separates the information needed to determine when interference is unacceptable from the mechanisms capable of controlling it. Request visibility resides at the application layer: application-level observations expose request progress, execution phases (e.g., prefill and autoregressive decoding), and latency headroom relative to a service-level objective (SLO). However, native application schedulers control only their own workloads and cannot directly regulate GPU submissions from competing processes.

Cross-process control resides at the GPU API and driver. Mechanisms at this layer can directly regulate submissions from competing processes through the CUDA Runtime, CUDA Driver, and Vulkan APIs. However, their native signals, such as kernel launch rates, queue occupancy, and hardware utilization, do not directly reveal application-level latency headroom. The same high GPU utilization can represent either productive concurrent execution when the foreground service has sufficient latency headroom or harmful interference when it violates its SLO.

\subsection{Limitations of Existing GPU Resource Management}
Table~\ref{tab:taxonomy} summarizes the limitations of existing GPU resource management approaches. Intra-framework schedulers, including Orca~\cite{ref-orca}, vLLM~\cite{ref-vllm}, SHEPHERD~\cite{ref-shepherd}, AlpaServe~\cite{ref-alpaserve}, Sarathi-Serve~\cite{ref-sarathi}, DistServe~\cite{ref-distserve}, Splitwise~\cite{ref-splitwise}, and Llumnix~\cite{ref-llumnix}, schedule batches and KV caches against exact request SLOs, but cannot directly regulate GPU submissions from competing processes. At a lower level, MIG~\cite{ref-mig} and Green Contexts statically partition SM resources, while MPS~\cite{ref-mps} can cap execution resources without providing an equivalent hard partition. CUDA shims~\cite{ref-baymax,ref-prophet,ref-tgs,ref-orion,ref-paella,ref-usher,ref-lithos} instead pace CUDA launches. None govern Vulkan queues, leaving shared L2 cache and HBM bandwidth exposed. Restricting CUDA workloads may therefore allow unmanaged Vulkan workloads to consume the released GPU capacity, undermining the intended performance isolation.

Cross-API schedulers address broader API coverage but still lack live request-level SLO feedback. XSched~\cite{ref-xsched} provides scheduling abstractions across accelerator backends, while KRYPTON~\cite{ref-krypton} coordinates CUDA and Vulkan through utilization-driven resource allocation and time-slicing. Consequently, their policies cannot distinguish productive concurrent execution from SLO-threatening interference, potentially sacrificing background throughput or failing to protect latency-critical requests. These limitations motivate a unified arbitration mechanism that connects live application-level SLO feedback with coordinated enforcement across heterogeneous GPU APIs.

\subsection{Characterizing Mixed-Workload Interference}
To understand how these limitations manifest in practice, we colocate Qwen2.5-Coder-1.5B (llama.cpp), BGE (CUDA), and vkmark (Vulkan) on an NVIDIA A100, with a decode SLO of 5.0\,ms ($1.35\times T_{\mathrm{solo}}$). Figure~\ref{fig:motivation} reveals three observations. First, partial enforcement redistributes contention: XSched-HPF reduces BGE throughput to 3\% of its solo rate, but unmanaged Vulkan throughput increases from 39\% to 62\%, leaving median TPOT at 10.50\,ms.
Second, time-based fairness does not ensure request-level SLO attainment. Our KRYPTON-style fair-slicing configuration coordinates CUDA and Vulkan through local policy reimplementation on the submission shim, yet rotating 20\,ms time slices interrupts active token generation, resulting in a median TPOT of 6.82\,ms and only 3.9\% SLO attainment. Finally, independent enforcement is insufficient: separate CUDA and Vulkan arbiters achieve only 2.2\% SLO attainment because the Vulkan arbiter lacks the foreground service's live SLO feedback. These observations suggest that effective GPU arbitration requires not only comprehensive enforcement coverage, but also coordinated decisions driven by application-level SLO feedback.

\begin{figure*}[!t]
  \centering\includegraphics[width=\textwidth]{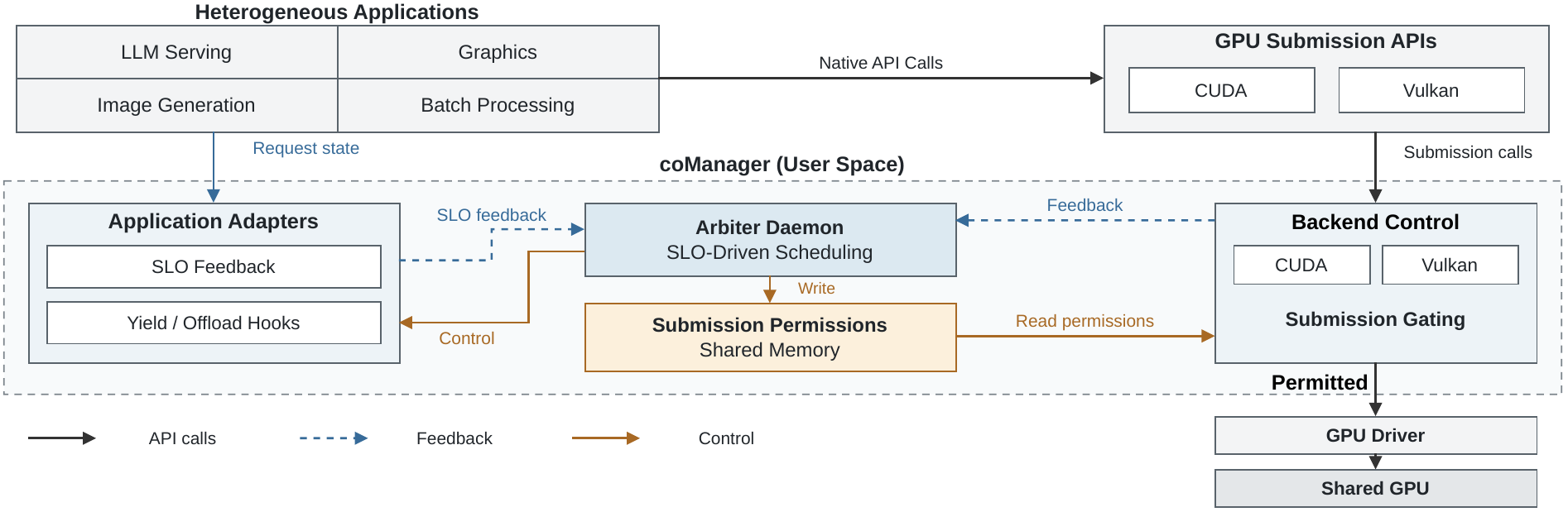}
  \caption{Architecture of \NAME{}. Adapters observe request state, report live SLO feedback, and expose yield and memory-offload hooks. The arbiter converts this feedback into submission permissions in shared memory; the backend control layer (CUDA and Vulkan API shims) enforces them before submissions reach the GPU driver.}\label{fig:caper-design}
\end{figure*}

\section{SLO-Driven GPU Coordination through API Gating}\label{system-model}

\subsection{System Overview}

Heterogeneous workloads differ in their execution models, software frameworks, and native schedulers, making a shared runtime impractical. Nevertheless, they ultimately submit commands to the same physical GPU. This common submission boundary provides a control point that applies across independent applications without requiring them to adopt a common execution model. \NAME{} therefore regulates when applications may submit new GPU work rather than modifying their internal schedulers or GPU drivers.

Figure~\ref{fig:caper-design} shows how \NAME{} connects application-level requirements to this boundary. Applications and users specify latency targets and priorities and declare supported suspension and memory-offload mechanisms through a interface implemented by adapters. These adapters report runtime feedback over a Unix domain socket (UDS). Interactive LLM services report active request concurrency and observed token latency, which an external Server-Sent Events (SSE) proxy can obtain from OpenAI-compatible endpoints without modifying the serving engine. Graphics applications expose their rendering requirements, and background workloads may report execution progress and batch boundaries.

The resource arbiter translates this feedback into GPU submission permissions maintained in shared memory. The backend control layer enforces these permissions by intercepting CUDA and Vulkan submission calls. Applications need not identify which external workloads cause interference, while backend enforcement need not interpret application-specific request semantics; both interact through the common permission state. Separating arbitration from enforcement therefore allows $M$ application integrations and $N$ enforcement backends to share a common control interface instead of requiring $M\times N$ pairwise integrations.

\subsection{GPU Submission Gating}

Rather than partitioning physical GPU resources, \NAME{} preserves native GPU scheduling and controls whether a process may issue new commands. The shared permission state defaults to \texttt{OPEN}, in which all participating processes submit concurrently. When foreground protection becomes necessary, \texttt{SLOT\_EXCLUSIVE}($s$) grants process $s$ exclusive submission permission among instrumented processes, subject to bounded exceptions for graphics workloads. \texttt{EXCLUSIVE\_NON\_SHIM} provides the same protection for an uninstrumented foreground service by blocking instrumented competitors, subject to the same bounded graphics exceptions.

For an instrumented process $s$, the permission rule is
\begin{equation}
\begin{aligned}
\text{allow}(s) \iff\;
    &(\text{armed}=0)
    \lor (\text{owner}\in\{\text{OPEN},s\})\\
    &\lor \big(
    \text{req\_prio}[s] < \text{owner\_prio}\\
    &\qquad \land \text{allow\_microslice}(s)
    \big).
\end{aligned}
\label{eq:gate}
\end{equation}
Here, \texttt{armed} indicates whether arbitration is enabled and \texttt{owner} identifies the process with exclusive submission permission. A process may use a bounded submission exception only when its registered priority is numerically smaller than the owner's priority and its per-window budget remains available (Section~\ref{sec:reclamation}).

The user-space backend is an \texttt{LD\_PRELOAD} shim that enforces this rule at CUDA Runtime, CUDA Driver, CUDA Graph, and Vulkan submission calls. Submission gating controls future submissions rather than the execution of already submitted commands: when permission is revoked, new commands wait in user space while previously queued GPU work completes naturally. This preserves native CUDA Graph execution and Vulkan swapchains without driver modifications, but makes enforcement latency dependent on outstanding GPU work. User-space backend cannot immediately interrupt long-running kernels or execution paths that bypass the intercepted APIs. XSched's Lv3 Time-Sliced Group (TSG) preemption is a candidate finer-grained backend, discussed in Section~\ref{sec:discussion}; the current implementation does not connect \NAME{} permission changes to XSched.

\subsection{SLO-Driven Scheduling}
\label{arbitration-policy}

\begin{figure}[!t]
  \centering\includegraphics[width=\columnwidth]{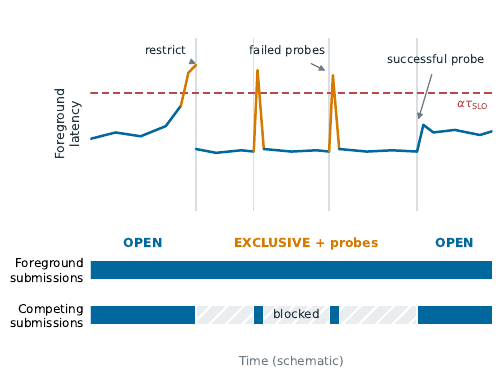}
  \caption{Schematic of SLO-driven submission control in the \texttt{llama.cpp} adapter. \NAME{} restricts competing submissions when foreground latency crosses a safety margin. Latency measured while competitors are blocked does not reveal ongoing contention, so the adapter periodically probes concurrent sharing with exponential backoff and resumes sharing after a successful probe. Failed probes can transiently increase latency. The timeline is illustrative and not drawn to scale.}\label{fig:control-timeline}
\end{figure}

Submission gating provides enforcement, but using it continuously would sacrifice GPU utilization and background throughput even when concurrent execution is harmless. \NAME{} therefore keeps sharing open while foreground workloads have sufficient latency headroom. The LLM adapters share this control pattern but use runtime-specific detection thresholds, prefill guards, and probe intervals. Applications specify their target latency $\tau_{\text{SLO}}$; in our LLM experiments, we express this target relative to isolated median decode latency:
\begin{equation}
\tau_{\text{SLO}}(M)=\kappa T_{\text{solo}}(M),
\end{equation}
where $\kappa>1$ is the allowed slowdown. The arbiter maintains $\widehat{\text{TPOT}}_{\text{open}}$ using measurements collected during concurrent sharing and permits sharing when this estimate is unavailable or satisfies $\widehat{\text{TPOT}}_{\text{open}}\leq\alpha\tau_{\text{SLO}}$, with $\alpha=0.92$ providing a safety margin.

For the \texttt{llama.cpp} adapter, detection proceeds in two stages. Stage~1 addresses long prefills with a watchdog enabled for prompts of estimated length $\hat{L}_{\text{in}}\geq256$. Its empirical prompt-length-dependent threshold is
\begin{equation}
\tau_{\text{TTFT}}(\hat{L}_{\text{in}})
=150+0.20\hat{L}_{\text{in}}
+16(\hat{L}_{\text{in}}/1024)^2\;\text{ms}.
\end{equation}
These empirical, configuration-specific coefficients are not operator profiles; other models or GPUs may require different values.
Stage~2 estimates live decode latency after at least five streamed tokens to reduce sensitivity to HTTP/SSE buffering jitter:
\begin{equation}
\text{TPOT}_{\text{live}}=\frac{t_k-t_1}{k-1},
\end{equation}
where $t_1$ and $t_k$ are the arrival timestamps of the first and $k$-th tokens. If the watchdog expires or $\text{TPOT}_{\text{live}}>\alpha\tau_{\text{SLO}}$, the arbiter restricts competing submissions for the remaining request execution.

Once competitors are blocked, low foreground latency no longer reveals ongoing contention. The adapters therefore exclude protected measurements and periodically probe concurrent sharing with one request. For \texttt{llama.cpp}, the probe interval starts at $1.5\,\text{s}$, doubles after each failure up to $8.0\,\text{s}$, and resets after success. A completed unprotected request with at least three tokens updates the open-sharing estimate and resets the failure counter when its TPOT is below the safety margin; shorter requests do not update it. Figure~\ref{fig:control-timeline} illustrates these transitions and the transient cost of failed probes.

\subsection{Exploiting Spare GPU Capacity}
\label{sec:reclamation}

\begin{figure}[!t]
  \centering\includegraphics[width=\columnwidth]{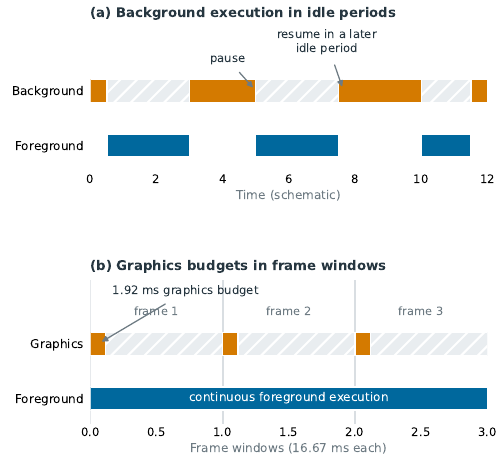}
  \caption{Schematic of spare-capacity utilization. (a) Waiting background work runs during inter-request idle periods, pauses when foreground work returns, and resumes in subsequent idle periods. (b) Frame-paced graphics receive a bounded submission budget within each frame window while a foreground request remains active. The timelines are illustrative and not drawn to scale.}\label{fig:spare-capacity}
\end{figure}

Restricting competing submissions protects foreground requests but can unnecessarily delay other workloads if spare capacity remains unused. \NAME{} reclaims this capacity in two forms: idle periods between foreground requests and bounded execution opportunities for graphics during active requests. P0--P3 are numerical priorities, not fixed roles. Most experiments use P0 for the LLM and P1 for the GUI; the GUI-smoothness experiment swaps these assignments so that the GUI satisfies Equation~\ref{eq:gate}'s strict-priority exception.

Interactive services leave idle periods between requests, but simply admitting all waiting background work can repeatedly favor higher-priority workloads and starve batch jobs. \NAME{} therefore grants a $2.0\,\text{s}$ execution credit to a background process that has been blocked for more than $4.0\,\text{s}$, temporarily elevating it above other background workloads and using round-robin selection among equally eligible processes. Credits limit wall-clock submission time rather than guaranteeing GPU execution time. When interrupted, the process retains its unused credit rather than receiving a new execution interval and resumes from the remainder in a subsequent idle period. A $160\,\text{ms}$ idle delay absorbs back-to-back foreground requests, while a minimum permission duration of $30\,\text{ms}$ reduces frequent state transitions; urgent foreground protection can still interrupt a running relief interval. Figure~\ref{fig:spare-capacity}(a) illustrates this pause-and-resume behavior.

Under sustained foreground saturation, a maximum hold duration of $10\,\text{s}$ triggers a brief yield to waiting background work. This mechanism deliberately trades strict SLO protection for background progress when no idle period exists, rather than claiming zero foreground cost in all regimes (Section~\ref{sec:eval-responsiveness}).

Frame-paced graphics present a different constraint: they require periodic GPU access even while a foreground request is active. \NAME{} therefore allows graphics workloads whose priority is numerically smaller than the current owner's to submit commands within a bounded per-frame budget when other competing submissions are restricted. For a $60\,\text{Hz}$ GUI, the budget is $1.92\,\text{ms}$ per $16.67\,\text{ms}$ frame window. The shim measures host-side rendering-path intervals with \texttt{CLOCK\_MONOTONIC} before VSync waits as a submission-time proxy, rather than claiming to measure exact GPU execution time. Further submissions wait until the next window once the budget is exhausted. This permits lightweight rendering alongside foreground inference while limiting interference from more demanding graphics workloads, as shown in Figure~\ref{fig:spare-capacity}(b).

\subsection{Implementation Details}
\label{sec:isolation}

Modern applications resolve GPU entry points through both linked symbols and runtime dispatch interfaces. The shim therefore interposes \texttt{dlsym}, \texttt{cuGetProcAddress}, \texttt{vkGetInstanceProcAddr}, and \texttt{vkGetDeviceProcAddr}, with a thread-local dispatch guard preventing recursive interception. Submission permissions and per-process counters reside in separate shared-memory pages; cache-line alignment reduces false sharing, and thread-local counters are flushed to shared memory once every 64 submissions to reduce cross-core synchronization on the fast path. Atomic per-window counters account for graphics budgets. A blocked shim rechecks permission and waits on a futex, while permission updates increment a shared epoch before waking waiters to prevent missed notifications.

Memory admission follows the same capability interface as compute coordination. When a joining application requires more memory than is available, \NAME{} requests lower-priority applications to release memory through cache release, CPU offload, model unloading, or context-window reduction. It selects the least disruptive supported operation sufficient to satisfy the deficit, serializes admission, and verifies available memory through NVML before admitting the new workload.

\NAME{} targets trusted single-node deployments rather than adversarial multi-tenant environments. Participating processes map the shared permission state as read-only, while writable counters remain separate. UDS disconnection releases a departing owner's exclusive permission for re-arbitration, wakes affected waiters, and triggers memory rechecks when needed. A heartbeat watchdog detects unresponsive processes after $20\,\text{s}$, with a grace period for model initialization. Revoking a hung process's submission permission neither cancels its submitted GPU work nor releases its VRAM. The implementation comprises approximately 1,280 lines of Python for the arbiter and application adapters and 455 lines of C11 for the submission shim. Table~\ref{tab:workloads} summarizes the integration of eight representative AI and graphics workloads, requiring 17--118 lines of adapter code.

\begin{table*}[!t]
\centering\footnotesize
\setlength{\tabcolsep}{2.6pt}
\renewcommand{\arraystretch}{1.08}
\begin{tabular}{@{}L{0.86in}L{1.32in}L{0.32in}L{1.00in}L{0.78in}L{0.98in}L{0.92in}R{0.30in}@{}}
\toprule
\textbf{Runtime} & \textbf{Model (benchmark)} & \textbf{Prio.} & \textbf{SLO target / load} & \textbf{Upward signal} & \textbf{Enforcement point} & \textbf{Reaction unit} & \textbf{SLOC} \\
\midrule
\multicolumn{8}{@{}l}{\emph{Foreground LLM serving}} \\
\texttt{llama.cpp}$^\ddagger$ & Qwen2.5-Coder-1.5B Q4 (HumanEval) & P0 & $5.0\,\text{ms}$ (solo $3.7$) & Prompt len + SSE & Shim / child signal & Next step; $2.5\,\text{s}$ restart & 118 \\
 & Qwen2.5-7B Q4, 4 slots (Dolly-15k) & P0 & $10.0\,\text{ms}$ (solo $7.2$) & & & & \\
\texttt{vLLM} 0.7.2$^{\dagger\ddagger}$ & Qwen3-0.6B BF16, 35 CUDA Graphs (HumanEval) & P0 & $8.0\,\text{ms}$ (solo $6.0$) & Prompt len + SSE & \texttt{cudaGraphLaunch} & 1 graph step & 64 \\
HF Transformers$^\dagger$ & OPT-125M FP16 (HumanEval) & P0 & $6.0\,\text{ms}$ (solo $4.4$) & Prompt len + SSE & Step lock + SSE proxy & 1 decode step & 46 \\
\midrule
\multicolumn{8}{@{}l}{\emph{Competing workloads: API-level gating}} \\
OpenAI Triton$^\dagger$ & GEMM + softmax (synthetic) & P3 & $2048^2$ FP32, 8 passes & Batch \texttt{req\_id} & \texttt{cuLaunchKernel} & Next JIT launch & 17 \\
ONNX Runtime 1.21 & BGE-base-en (MS MARCO) & P3 & Batch 8 / 32 & Batch \texttt{req\_id} & \texttt{cuLaunchKernel} & Next op + drain & 19 \\
Vulkan & \texttt{vkmark} (cube, shading, effect2d) & P0--P3 & $60\,\text{Hz}$ GUI / uncapped & Render $\mu$s & \texttt{vkQueueSubmit} & Next submit & 24 \\
\midrule
\multicolumn{8}{@{}l}{\emph{Competing workloads: cooperative yielding}} \\
Diffusers & SDXL-Base-1.0 (MS COCO) & P2 & $1024^2$, 30 steps & Step progress & Denoise step + offload & 1 step; $7\,\text{s}$ offload & 53 \\
ONNX Runtime 1.21 & Whisper-small.en (LibriSpeech) & P3 & Per-clip transcription & Clip queue & Inter-clip yield & 1 clip ($0.4\text{--}1.3\,\text{s}$) & 47 \\
\bottomrule
\end{tabular}
\caption{Eight workload integrations, grouped by scheduling role and enforcement mechanism. Default foreground targets use $\tau_{\text{SLO}}\approx1.35\times T_{\text{solo}}$; targets and solo median decode latencies (in parentheses) are rounded as shown. BGE uses batch 8 in steady-state runs and 32 in dynamic traces. Most experiments assign P0 to the foreground LLM; the GUI-smoothness experiment instead assigns P0 to the GUI and P1 to the LLM. SLOC counts adapter code. $^\dagger$No changes to the core arbiter or shim. $^\ddagger$Also evaluated as a P2 background batch generator.}\label{tab:workloads}
\end{table*}

\section{Evaluation}\label{evaluation}

We evaluate \NAME{} on an NVIDIA A100 80\,GB PCIe GPU (CUDA 12.4, Driver 550.54, NVIDIA Vulkan ICD) across eight representative AI and graphics workloads. We first examine foreground SLO attainment (\S\ref{sec:eval-slo}) and the background throughput retained under SLO constraints (\S\ref{sec:eval-throughput}), followed by graphics responsiveness and starvation mitigation (\S\ref{sec:eval-responsiveness}). We then evaluate enforcement latency (\S\ref{sec:eval-enforcement}), workload extensibility and runtime overhead (\S\ref{sec:eval-overhead}), and finally memory admission and fault recovery (\S\ref{sec:eval-robustness}).

Table~\ref{tab:workloads} groups the workloads by the role they play in the evaluation. The foreground runtimes span single-request decoding, four-slot continuous batching in \texttt{llama.cpp}, and CUDA Graph execution in \texttt{vLLM}. Competing workloads are ordered by reaction granularity: Triton, BGE, and \texttt{vkmark} are gated by the shim at their next API submission, whereas SDXL and Whisper yield cooperatively at denoising-step or clip boundaries. This range allows the evaluation to separate the effect of the control policy from that of enforcement granularity (Sections~\ref{sec:eval-slo} and~\ref{sec:eval-enforcement}) and to test integration without core changes (Section~\ref{sec:eval-overhead}). Experiment-specific arrival rates, burst patterns, and contention phases are described together with the corresponding results.

HumanEval requests generate 32 output tokens and arrive at $1.0\,\text{req/s}$ in steady-state runs. BGE uses batch size 8 in steady-state colocation and 32 in dynamic traces. The 7B experiments use variable-length Dolly-15k prompts, including approximately $5.2\text{K}$-token cold-prefill cases.

We report SLO attainment over all sent requests, counting incomplete or timed-out requests as violations, together with TPOT and inter-token latency (ITL). Unless stated otherwise, results are aggregated over three trials. Steady-state experiments use $\tau_{\text{SLO}}\approx 1.35\times T_{\text{solo}}$, while dynamic and headroom experiments explore more relaxed targets. NVML logs show that colocated load can keep the GPU at boost clocks and make gated latency slightly lower than an isolated low-rate run; we therefore compare systems under identical arrival traces and treat solo execution as a reference rather than assuming that isolation is always faster.

\begin{figure*}[!t]
\centering\includegraphics[width=\textwidth]{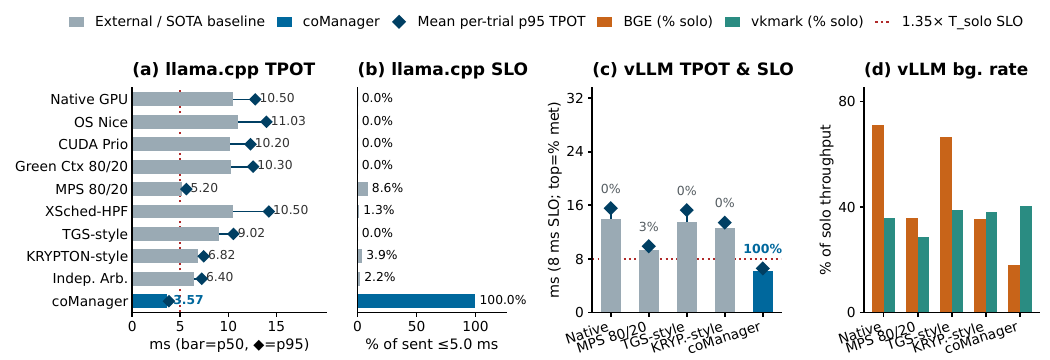}
\setlength{\abovecaptionskip}{3pt}
\caption{Three-way CUDA+Vulkan comparison at $\tau_{\text{SLO}} \approx 1.35\times T_{\text{solo}}$ on (a--b) \texttt{llama.cpp} Qwen2.5-Coder-1.5B and (c--d) \texttt{vLLM} (PagedAttention + 35 CUDA Graphs). Bars and diamonds show unweighted means over three trials of per-trial p50 and p95 request TPOT; SLO bars show means of per-trial attainment over sent requests. TGS-style and KRYPTON-style are local policy reimplementations on our shim, not the original systems.}\label{fig:main-result}
\end{figure*}

\begin{figure*}[!t]
\centering\includegraphics[width=\textwidth]{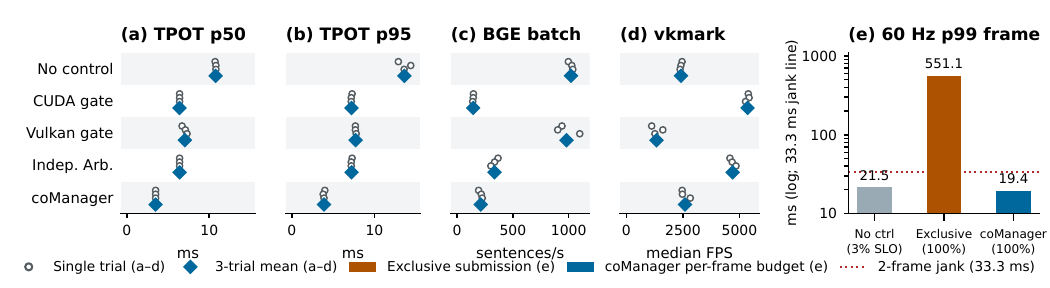}
\setlength{\abovecaptionskip}{3pt}
\caption{(a--d) Latency and throughput across five control scopes (3 trials/row). (e) $60\,\text{Hz}$ Vulkan GUI p99 frame time (dotted line: $33.3\,\text{ms}$ two-frame stutter threshold) co-running with a foreground LLM service and BGE.}\label{fig:arbitration}
\end{figure*}

\begin{figure*}[!t]
\centering\includegraphics[width=\textwidth]{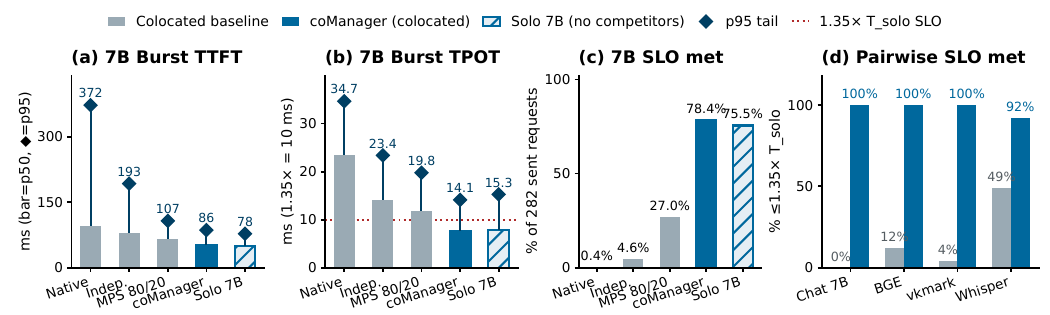}
\setlength{\abovecaptionskip}{3pt}
\caption{(a--c) 7B continuous batching versus \texttt{Solo 7B} on identical arrival traces ($282$ sent requests/system across three $60\,\text{s}$ trials). SLO attainment is pooled over all sent requests; latency bars and diamonds are unweighted means of per-trial p50 and p95 values. (d) Separate pairwise tests with the Qwen2.5-Coder-1.5B foreground at a $5.0\,\text{ms}$ SLO.}\label{fig:scaleup-7b}
\end{figure*}

\subsection{Foreground SLO Attainment}\label{sec:eval-slo}

\textbf{SLO attainment under three-way contention.}
Figure~\ref{fig:main-result} compares three-way contention involving a foreground LLM, CUDA BGE, and Vulkan rendering. The KRYPTON-style and TGS-style baselines are local policy reimplementations running on our submission shim, rather than the original KRYPTON and TGS systems; XSched-HPF uses the original XSched implementation. The tested baseline configurations attain at most $8.6\%$ foreground SLO attainment, whereas \NAME{} attains $100\%$ with both \texttt{llama.cpp} and \texttt{vLLM}. CUDA-only partitioning and rate control leave Vulkan free to consume released capacity, while the tested cross-API time-slicing configurations interrupt latency-critical requests without request-level SLO feedback. XSched additionally requires disabling CUDA Graphs in \texttt{llama.cpp}, and its queue wrapper increases latency even before colocation. Figure~\ref{fig:arbitration}(a--d) reaches the same conclusion across five control scopes: single-API gates leave the other path unmanaged, and independent arbiters lack shared SLO feedback.

\textbf{SLO attainment under bursty requests.}
Figure~\ref{fig:scaleup-7b}(a--c) tests whether external coordination remains effective when the foreground already performs intra-framework continuous batching. Dolly-15k requests alternate between $6\,\text{s}$ at $2.5\,\text{req/s}$ and $6\,\text{s}$ at $0.5\,\text{req/s}$, and native execution and static MPS resource limits degrade severely under these bursts. \NAME{} attains $78.4\%$ pooled SLO attainment (221/282 requests), with per-trial median end-to-end latencies averaging $325.2\,\text{ms}$. Solo 7B attains $75.5\%$ (213/282) with a corresponding average of $330.4\,\text{ms}$ on the same arrival traces, so colocation nearly matches solo attainment, although this aggregate comparison does not attribute the remaining violations. Long cold prefills of approximately $5.2\text{K}$ tokens expose a different interference phase from decode: Stage~1 reduces mean TTFT to $1{,}186\,\text{ms}$, compared with $1{,}391\,\text{ms}$ using Stage~2 alone and $2{,}959\,\text{ms}$ under native execution, showing why protection must cover both prefill and decoding.

\textbf{SLO attainment across competing workloads.}
Figure~\ref{fig:scaleup-7b}(d) holds the foreground fixed and varies the competing workload. Pairwise tests with the Qwen2.5-Coder-1.5B foreground reach $100\%$ attainment with 7B Chat, BGE, and \texttt{vkmark}, but $92.2\%$ with Whisper, which uses cooperative inter-clip yielding. Its coarser reaction granularity limits protection compared with API-level gating, indicating that enforcement granularity, and not only policy choice, bounds the protection that can be attained.

\begin{figure*}[!t]
\centering\includegraphics[width=\textwidth]{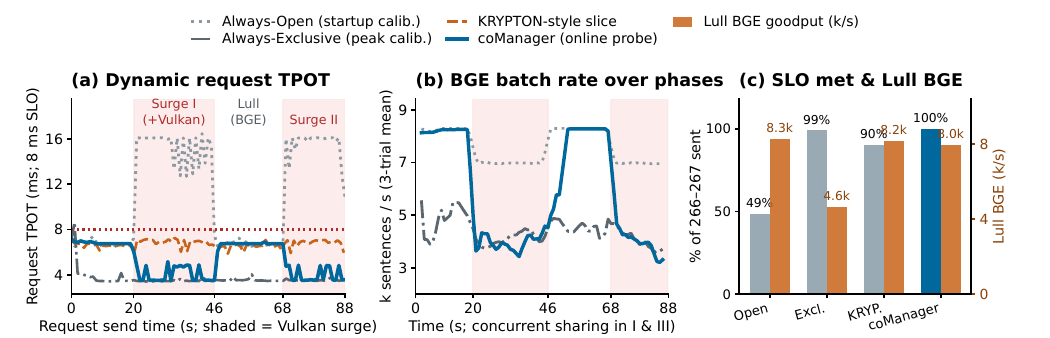}
\setlength{\abovecaptionskip}{3pt}
\caption{Four-phase dynamic contention ($88\,\text{s}\times 3$ paired trials, $266$--$267$ sent requests/policy, $\tau_{\text{SLO}} = 8.0\,\text{ms} \approx 2.15\times T_{\text{solo}}$). CUDA BGE runs throughout with batches of 32 synthetic texts; Vulkan \texttt{vkmark} joins during load surges in $[20,46]\,\text{s}$ and $[68,88]\,\text{s}$. Instrumentation differs across configurations. (a) Per-request TPOT over time; (b) rolling BGE throughput; (c) overall SLO attainment and mean lull BGE throughput.}\label{fig:dynamic}
\end{figure*}

\begin{figure*}[!t]
\centering\includegraphics[width=\textwidth]{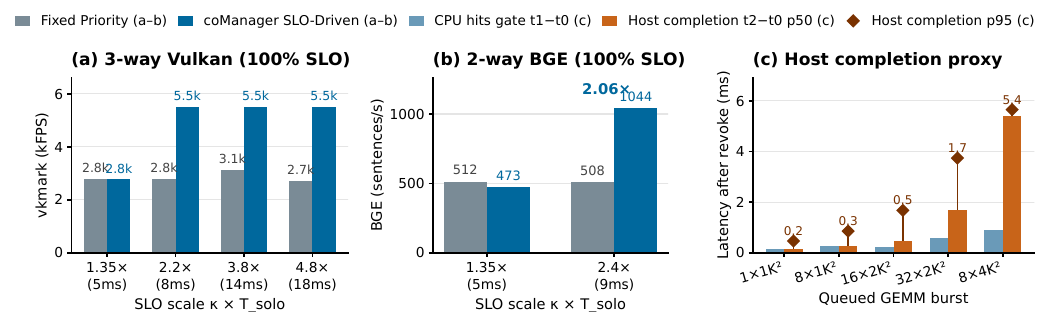}
\setlength{\abovecaptionskip}{3pt}
\caption{(a--b) Background throughput vs.\ SLO factor $\kappa$ ($100.0\%$ attainment in all bars). (c) Post-revocation CPU gate delay ($t_1-t_0$) and host-observed stream-completion time ($t_2-t_0$; bar = p50, $\blacklozenge$ = p95). Completion timestamps come from host-side CUDA event synchronization and are clamped to be no earlier than the observed CPU gate timestamp.}\label{fig:policy}
\end{figure*}

\subsection[Background Throughput under SLO Constraints]{Background Throughput under SLO Constraints}\label{sec:eval-throughput}

Although restricting competing submissions protects foreground SLOs, doing so can also discard throughput that the target does not require. We next evaluate how much background throughput \NAME{} preserves while meeting foreground SLO targets.

\textbf{Throughput under changing contention.}
Figure~\ref{fig:dynamic} compares four policy configurations under the same phase schedule and request-generation settings. The foreground receives approximately $1.0\,\text{req/s}$ (89 requests per trial), BGE repeatedly processes batches of 32 synthetic texts, and Vulkan joins during two surges. Always-Open runs without shim interception, while the controlled configurations use the shim mechanisms required by their policies; the comparison therefore does not isolate policy from instrumentation. Always-Open preserves background throughput but attains only $48.7\%$ of SLOs overall, whereas Always-Exclusive reaches $99.3\%$ at the cost of $44\%$ of lull BGE throughput. KRYPTON-style slicing avoids permanent exclusion but interrupts active requests during surges and attains $90.2\%$ overall. \NAME{} achieves $100\%$ SLO attainment and, during lulls, delivers $1.72\times$ the BGE throughput of Always-Exclusive while remaining $3.6\%$ below Always-Open. The timeline shows the adapter detecting the first surge within five tokens, restricting competitors, and reopening sharing through a later probe.

\textbf{Throughput under different SLO targets.}
Figure~\ref{fig:policy}(a--b) measures how additional SLO headroom is converted into useful work. Relaxing $\kappa$ allows \NAME{} to remain in concurrent sharing and provides up to $2.06\times$ the BGE throughput of static priority while retaining $100\%$ attainment. The improvement comes from avoiding unnecessary exclusion when the target permits sharing, not from weakening enforcement when protection is needed.

\textbf{Throughput under CUDA-only contention.}
The pure-CUDA comparison shows that these throughput gains do not follow solely from covering Vulkan. The KRYPTON-style configuration and \NAME{} both attain $100\%$ in this setting, but \NAME{} delivers $545.5$ sentences/s of BGE throughput versus $96.8$, a $5.6\times$ improvement over the tested configuration. Its fixed time slices grant GPU access regardless of request-level headroom, whereas \NAME{} leaves harmless sharing open. MPS Default also meets the SLO in a simple two-way pure-CUDA case, indicating that coordination is unnecessary when native sharing already satisfies the target.

\begin{figure}[!t]
\centering\includegraphics[width=\columnwidth]{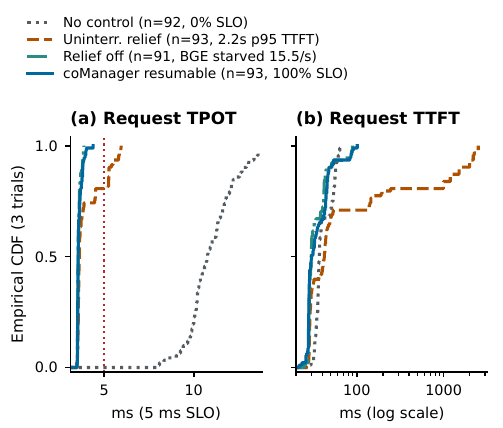}
\caption{Empirical CDFs ($3\times 30\,\text{s}$ trials, $n = 91\text{--}93$ requests/curve) across four starvation-relief designs.}\label{fig:tails}
\end{figure}

\subsection[Graphics Responsiveness and Starvation Mitigation]{Graphics Responsiveness and Starvation Mitigation}\label{sec:eval-responsiveness}

\textbf{Graphics responsiveness.}
Frame-paced graphics cannot wait for an idle period, so Figure~\ref{fig:arbitration}(e) uses a GUI-first configuration with GUI=P0 and LLM=P1, satisfying the shim's strict-priority graphics exception. Exclusive submission without exceptions restores $100\%$ LLM attainment but raises GUI p99 frame time to $551.1\,\text{ms}$. Bounded per-frame budgets retain $100\%$ attainment and reduce p99 frame time to $19.39\,\text{ms}$, close to $21.46\,\text{ms}$ without control. This does not establish the same exemption under the LLM-first P0/P1 assignment used elsewhere.

\textbf{Background progress.}
Figure~\ref{fig:tails} compares starvation-relief designs. Disabling relief reduces BGE to $15.5$ sentences/s, but an uninterruptible $2.5\,\text{s}$ relief interval inflates p95 TTFT to $2{,}213.3\,\text{ms}$ and lowers attainment to $80.6\%$. The default $2.0\,\text{s}$ resumable credit retains $100\%$ attainment and sustains $212.2$ sentences/s. Resumable credits preserve unused execution opportunity instead of shifting the SLO cost to arriving foreground requests. Different credit durations prevent this comparison from isolating preemptibility alone.

\textbf{Parameter sensitivity.}
Sweeping $\tau_{\text{idle}}\in\{40,160,320\}\,\text{ms}$ and $T_{\text{starve}}\in\{2,4,12\}\,\text{s}$ preserves $100\%$ foreground attainment while redistributing throughput between BGE ($317.6\rightarrow122.7$ sentences/s) and \texttt{vkmark} ($2{,}636\rightarrow3{,}391$ FPS), indicating that these parameters primarily control background allocation rather than foreground safety.

\textbf{Trade-offs under sustained saturation.}
Sustained saturation exposes the limit of this policy. With no inter-request idle periods, the maximum hold duration must eventually yield to background work; \NAME{} then attains $87.1\%$ while sustaining $112.3$ sentences/s of BGE throughput. This result makes the fairness trade-off explicit rather than treating starvation relief as free SLO protection.

\subsection{Enforcement Latency}\label{sec:eval-enforcement}

Figure~\ref{fig:policy}(c) shows why submission permission alone does not determine enforcement latency. Median CPU gate delay stays below $1\,\text{ms}$ at all tested queue depths (p95 $\le2.46\,\text{ms}$), but the host-observed completion proxy reaches a $5.38\,\text{ms}$ median with many GEMMs queued, so outstanding GPU work dominates reaction time. Kernels that bypass the intercepted APIs exceed this boundary, where hardware preemption remains a candidate backend only (Section~\ref{sec:discussion}).

\begin{figure}[!t]
\centering\includegraphics[width=\columnwidth]{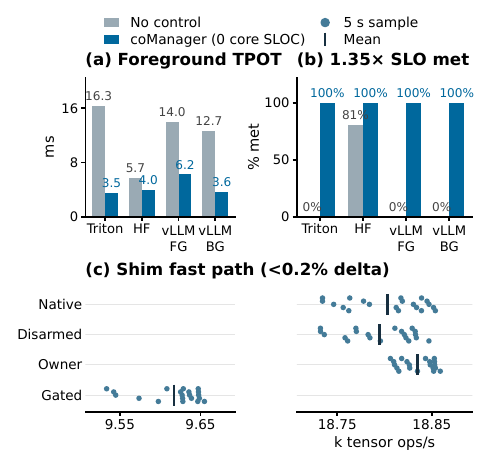}
\caption{(a--b) Zero-core-change integration of Triton, HuggingFace Transformers, and \texttt{vLLM}, with \texttt{vLLM} evaluated in both foreground (\texttt{FG}) and background (\texttt{BG}) roles. (c) Shim fast-path throughput ($<0.2\%$ overhead).}\label{fig:onboarding}
\end{figure}

\subsection{Extensibility and Runtime Overhead}\label{sec:eval-overhead}

\textbf{Workload integration.}
Figure~\ref{fig:onboarding} evaluates zero-core-change integration of Triton, HuggingFace Transformers, and \texttt{vLLM}. Background \texttt{vLLM} is particularly demanding because it combines six request loops, continuous batching, PagedAttention, and CUDA Graphs. Uncontrolled contention meets none of the $77$ foreground requests, whereas gating background graph launches restores $100\%$ attainment while sustaining $176.5$ tokens/s on background \texttt{vLLM}. Table~\ref{tab:workloads} reports the corresponding adapter sizes: the eight integrations require 17--118 lines of adapter code, and the runtimes marked with a dagger need no changes to the core arbiter or shim.

\textbf{Runtime overhead.}
The shim's fast-path overhead remains below $0.2\%$. Instrumenting the foreground service changes \NAME{}'s TPOT by only $0.02\,\text{ms}$ in the pure-CUDA configuration, indicating negligible cost from its own submission shim. Arbiter decisions remain below $0.44\,\text{ms}$ with up to six registered processes (Figure~\ref{fig:admission}b).

\subsection{Memory Admission and Fault Recovery}\label{sec:eval-robustness}

\begin{figure}[!th]
\centering\includegraphics[width=\columnwidth]{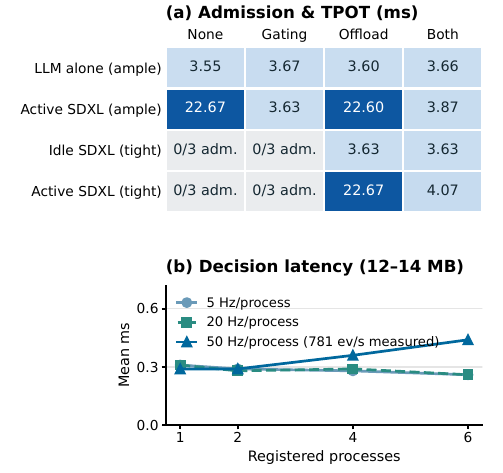}
\caption{(a) Admission and TPOT with no control, API gating, memory offload, or both (\texttt{0/3 adm.} = OOM). (b) Arbiter decision latency across 1--6 registered processes; the parenthetical event rate is measured at the arbiter.}\label{fig:admission}
\end{figure}

Under a constrained VRAM budget, selective SDXL offload admits the foreground service in all three trials, while admission without offload encounters OOM in all three. Figure~\ref{fig:admission}(a) shows their complementary roles: gating cannot resolve memory pressure, while offload alone cannot prevent active contention after admission.

Table~\ref{tab:faults} reports observed fault-injection outcomes of five scenarios covering crash, hang, concurrent-join, and disarm paths; these tests do not establish zero VRAM leakage or freedom from all admission races and lost wakeups. In particular, F2 checks only for a $1$\,GB VRAM decrease and does not issue a new join, while F4 admits two servers whose combined models fit within the configured budget. These results support the current single-node implementation, although they do not claim scalability to large multi-tenant deployments.

\begin{table}[!ht]
\centering\footnotesize
\setlength{\tabcolsep}{3.0pt}
\renewcommand{\arraystretch}{1.08}
\begin{tabular}{@{}L{0.84in}L{0.94in}L{1.36in}@{}}
\hline
\textbf{Fault (3 trials)} & \textbf{Detection} & \textbf{Recovery Outcome} \\
\hline
F1: \texttt{SIGKILL} owner & UDS EOF ($<2\,\text{ms}$) & Reset open; P0 re-joins $2.7\,\text{s}$ \\
F2: Crash w/ VRAM          & UDS EOF + NVML            & VRAM fell $>1$\,GB; join untested \\
F3: Hung process           & Heartbeat timeout         & BGE progress observed \\
F4: Parallel joins         & Serialized join           & Both servers admitted in $3/3$ trials \\
F5: Disarm active gate     & Monotonic \texttt{epoch}  & Launch and gate activity observed \\
\hline
\end{tabular}
\caption{Fault-injection results across crashes, hangs, and races.}\label{tab:faults}
\end{table}

\section{Related Work}\label{related-work}

\paragraph{Intra-framework DNN and LLM serving.}
DNN serving frameworks such as Clipper~\cite{ref-clipper}, PRETZEL~\cite{ref-pretzel}, Nexus~\cite{ref-nexus}, InferLine~\cite{ref-inferline}, Clockwork~\cite{ref-clockwork}, SHEPHERD~\cite{ref-shepherd}, and AlpaServe~\cite{ref-alpaserve} schedule operator graphs against deadlines using predictable profiles. Autoregressive LLM frameworks handle dynamic sequence lengths and KV caches: Orca~\cite{ref-orca} introduced continuous batching; vLLM~\cite{ref-vllm} and SGLang~\cite{ref-sglang} pair paged KV caches with FlashAttention~\cite{ref-flashattn} and CUDA Graphs; Sarathi-Serve~\cite{ref-sarathi}, DistServe~\cite{ref-distserve}, and Splitwise~\cite{ref-splitwise} mitigate prefill-decode interference; InfiniGen~\cite{ref-infinigen} and ServerlessLLM~\cite{ref-serverlessllm} speed up KV-cache and checkpoint loading; and MuxServe~\cite{ref-muxserve}, VTC~\cite{ref-vtc}, Llumnix~\cite{ref-llumnix}, and NVIDIA Dynamo~\cite{ref-dynamo} schedule across homogeneous LLM instances. \NAME{} is complementary: it leaves intra-framework optimizations untouched while using live SLO feedback to regulate external batch, JIT~\cite{ref-triton}, and Vulkan processes.

\paragraph{GPU multiplexing and joint memory management.}
TimeGraph~\cite{ref-timegraph} and Gdev~\cite{ref-gdev} schedule GPU commands in open-source OS drivers, while AvA~\cite{ref-ava} interposes at hypervisor boundaries; cluster schedulers such as Gandiva~\cite{ref-gandiva}, HiveD~\cite{ref-hived}, PipeSwitch~\cite{ref-pipeswitch}, and AntMan~\cite{ref-antman} share GPUs across training jobs. For single-GPU colocation, BayMax~\cite{ref-baymax} and Prophet~\cite{ref-prophet} model queuing delay; REEF~\cite{ref-reef}, Paella~\cite{ref-paella}, Orion~\cite{ref-orion}, USHER~\cite{ref-usher}, and LithOS~\cite{ref-lithos} schedule kernels via offline profiles, spatial masks, or device queues; Salus~\cite{ref-salus} centralizes execution in one monolithic framework; MIG~\cite{ref-mig} and MPS~\cite{ref-mps} partition SMs or merge CUDA contexts; and TGS~\cite{ref-tgs} pairs CUDA launch pacing with Unified Memory (UVM) paging. Unlike CUDA-only or offline-profiled mechanisms, \NAME{} needs no operator profiling, coordinates CUDA, JIT, and Vulkan together, and supports cooperative startup memory offload beyond page-level UVM swapping.

\paragraph{Cross-API and cross-XPU preemption.}
XSched~\cite{ref-xsched} unifies API launch blocking (Lv1), driver-queue deactivation (Lv2), and hardware TSG preemption (Lv3) behind preemptible \texttt{XQueue}s across multiple accelerator families under static priority or utilization-cap policies. KRYPTON~\cite{ref-krypton} intercepts kernel-driver \texttt{ioctl}s, traps command-buffer writes via memory protection keys and \texttt{SIGSEGV} handlers, and adjusts per-process time slices from NVML utilization quotas. Both regulate multiple processes at the GPU execution layer, yet neither observes whether live user requests have remaining latency headroom: static priority discards background throughput when open concurrent sharing already meets a relaxed target, whereas utilization time-slicing interrupts multi-token requests and disables concurrent sharing whenever Vulkan co-runs. \NAME{} links live request-level SLO feedback to cross-API submission control through one shared submission-permission state, adapting online without unifying application execution models; we treat XSched's Lv3 TSG backend only as a candidate mechanism for closed-source loops and do not integrate it.

\section{Discussion and Limitations}\label{sec:discussion}
\paragraph{User-space gating vs.\ hardware preemption.}
\NAME{} separates when to revoke permission from how revocation is enforced. User-space shim blocks new API calls with a sub-millisecond median while preserving CUDA Graphs and Vulkan; already-queued stream kernels finish naturally. Figure~\ref{fig:policy}(c) reports a $0.16\text{--}5.38\,\text{ms}$ range for a host-observed stream-completion proxy rather than device-timestamped drain latency. XSched's Lv3 Time-Sliced Group (TSG) preemption~\cite{ref-xsched} is a candidate finer-grained backend for long monolithic kernels or closed-source \texttt{cuBLASLt} loops. An independent XSched HPF microbenchmark yields a $0.67\,\text{ms}$ median foreground GEMM completion time when CUDA Graph capture is not needed; it does not exercise \NAME{} permission transitions or demonstrate an integrated hardware preemption backend. Host-side graphics budgets limit submissions rather than exact GPU execution time and therefore depend on command-buffer granularity.

\paragraph{Multi-GPU tensor parallelism.}
Running 32B--70B models across 2--4 GPUs via Tensor Parallelism (TP) executes NCCL \texttt{all-reduce} barriers at every layer, so gating Rank~0 alone would stall peer GPUs. Supporting TP requires acquiring exclusive submission permission together across all GPUs in the rank group while exempting collective communication streams.

\paragraph{Cooperative startup memory offload and portability.}
Cooperative startup memory offload ($6.99\,\text{s}$ to move SDXL weights to host RAM; $\sim 2.5\,\text{s}$ to restart a background \texttt{llama.cpp} process with a smaller KV-cache context) serves strictly as a model-loading OOM safeguard rather than a steady-state action; pairing \NAME{}'s memory-offload hooks with pipelined weight switching~\cite{ref-pipeswitch,ref-serverlessllm} or virtual-memory sleep modes~\cite{ref-vllm} can shorten startup further. While all experiments use one NVIDIA A100 PCIe GPU (modeling 16\,GB capacity via VRAM reservations and $60\,\text{Hz}$ VSync via swapchain pacing), keeping submission-permission state in POSIX shared memory avoids privileged loadable kernel modules (LKMs) and driver-specific \texttt{ioctl} parsing~\cite{ref-krypton}, allowing straightforward porting to unprivileged containers, GDDR6X workstations, Wayland/WebGPU compositors, and ARM64 Tegra (\texttt{nvgpu}) devices by swapping the NVML memory check for \texttt{/proc/meminfo} or Linux memory pressure stall information (PSI).

\section{Conclusion}
Coordinating heterogeneous GPU workloads requires neither merging diverse codebases into a single monolithic framework nor guessing request deadlines from GPU utilization. By linking live SLO feedback to cross-API submission control through shared submission permissions---probing open concurrent sharing with runtime-specific timing and reclaiming idle gaps and priority-bounded GUI frame budgets---\NAME{} sustains interactive SLOs across dynamic CUDA, JIT, and Vulkan workloads while delivering $1.72\times$ higher background throughput than static priority whenever latency headroom permits. Its user-space implementation preserves native application schedulers and requires no GPU driver modifications. By separating application-level scheduling decisions from GPU submission control, \NAME{} provides a practical approach to coordinating independently developed applications on shared GPUs.

\section{AI USE}
The authors conceived the system design. We used GPT Astra 6, Kimi K3.1, and Gemini Carbon to brainstorm bounded subproblems and assist with experiments, paper writing, and revision. We reviewed and selected useful suggestions.

\end{document}